\documentclass[%
 reprint,
 amsmath,amssymb,
 aps,
]{revtex4-2}
\usepackage{amsbsy}
\usepackage{amsmath}
\usepackage{graphicx}
\usepackage{dcolumn}
\usepackage{bm}
\usepackage{booktabs} 
\usepackage{hyperref}
\newcommand*\Bell{\ensuremath{\boldsymbol\ell}}
\begin{document}

\preprint{APS/123-QED}

\title{Rheological Equivalence of Extensional and Arbitrary Flows}

\author{Jason Palin$^{1,2,*}$}
\author{Charley Schaefer$^{1,2,\ddag}$}%
\affiliation{%
 $^1$ School of Physics and Astronomy, University of Leeds, UK, \\
 $^2$ Astbury Centre for Structural Molecular Biology, University of Leeds, UK \\
 $\ast$ ncsb0936@leeds.ac.uk; \(\ddag\) c.schaefer@leeds.ac.uk
}%

\begin{abstract}
Measuring the rheological response of complex fluids to extensional or shear-free flow is in general less straightforward than measuring rheological response to other flows like shear. Recently, a rheological equivalence was discovered between stress response to steady simple shear and planar
extensional flow, which allows for prediction of the response to the latter from the response to the former, but under unclear constitutive conditions. Here we establish these conditions and generalize these results to show equivalence results between shear-free flow and near-arbitrary flows, along with the existence of a stronger equivalence in the case of steady planar flows. 
\end{abstract}

\maketitle

Rheological experiments apply a variety of different flows to control and investigate the stress response of materials, such as simple shear, oscillatory shear, extensional flow, and complex flows mixing together more basic types \cite{Macosko1994}. These classes can be further narrowed down by conditions like flows being steady or time-varying, or being planar or three-dimensional.  While the use of torsional rheometers to apply shear flows is well-established, creating experimental apparatuses for extensional flow which can adequately measure properties like extensional viscosity has been more difficult \cite{petrie2006extensional}. Measuring extensional viscosity accurately requires the application of flow which is shear-free, spatially uniform, and persistent enough for the material to reach the steady state, which has historically been challenging \cite{petrie2006extensional} \cite{petrie2006one} \cite{james1993critical}. While advances have been made for uniaxial extensional flow \cite{keshavarz2015studying, connell2022influence, haward2012optimized, haward2023extensional}, planar extension is more scarce. It has
required dedicated instruments such as rotary-clamp planar rheometers for
melts \cite{hachmann2003rheometer}, special slit dies  \cite{drabek2023measurement}, modified filament stretching \cite{nguyen2015response} or optimized stagnation-point microfluidics  \cite{haward2012optimized}. Shear and mixed flows, by contrast, are routinely accessible in rotational rheometers, four-roll mills and cross-slots, and by flow birefringence. Results that map these flows rigorously onto shear-free extension offer a practical route to extensional material functions which bypasses experimental limitations. 

In a recent paper, King and McKinley \cite{king2026kinematic} discovered a rheological equivalence between stress response to steady simple shear and planar extensional flow, which allowed for the prediction of the response to the latter from the response to the former and hence provided a method of bypassing some of the difficulties for a certain class of extensional flow. To state their result precisely, let $\bm{L}=\frac{\partial\bm{v}}{\partial \bm{x}}$ be the velocity gradient of a flow and $\mathbf{D}=\frac{1}{2}(\bm{L}+\bm{L}^T)$ the rate of deformation tensor.  Motivated by the kinematic equivalence of steady simple shear and planar extension lying on the same lines of invariant maps of the strain rate tensor \cite{sawyers1977possible} \cite{chong1990general}, they constructed an ``effective extension rate'' by projecting the strain-rate tensor onto the most tensile principal axis:
\begin{equation*}
    \overset{\cdot}{\epsilon}_\mathrm{eff}=\bm{e}'_1\cdot\mathbf{D}\cdot \bm{e}'_1=\frac{\overset{\cdot}{\gamma}\sigma_{12}}{\Delta\sigma},
\end{equation*}
where $\bm{e}'_1$ is the most tensile principal axis, $\overset{\cdot}{\gamma}$ is the shear rate, $\sigma_{12}$ the shear stress, and $\Delta\sigma\equiv \sqrt{N_1^2+4\sigma_{12}^2}$ with $N_1$ the first normal stress difference. They showed that using this the steady planar extensional viscosity could be reconstructed entirely from quantities yielded in simple shear flow, with theoretical confirmation from  several constitutive equations and experimental confirmation from rheological data of polyisobutylene and low density polyethylene fluids. While they claimed that this equivalence holds for any materially objective constitutive equation, Hillebrand pointed out in Ref.~\cite{hillebrand2026comment} that it actually fails for several standard models such as the finitely extensible nonlinear elastic (FENE) \cite{warner1972kinetic} and K-BKZ \cite{bernstein1963study} constitutive models. Here we show that the equivalence of King \& McKinley is a special case of a more general one, and we establish when it holds. 

In the following we first define a ``principal-stretch'' (PS) class of constitutive equations in which flow changes the microstructure only by stretching it along its own principal axes. The PS class includes the upper-convected Maxwell (UCM) \cite{bird1987dynamics}, PTT \cite{PhanThien1977}, FENE-P, Rolie-Poly \cite{likhtman2003simple}, Giesekus \cite{Giesekus1982}, and Johnson-Segalman \cite{Johnson1977} models, but importantly does not include the FENE dumbbell \cite{bird1987dynamics} and K-BKZ models mentioned by Ref.~\cite{hillebrand2026comment}, and also does not include White-Metzner \cite{white1963development}, and multimode-models. 
We show for this class a general flow equivalence (GFE): for nearly arbitrary (homogenous and time-dependent) flows, the principal stresses coincide at every moment with those of a shear-free flow defined by the strain-rate tensor projected onto the principal stress axes, so that the stress tensors of both flow conditions differ only by a rotation. The equivalence of Ref.~\cite{king2026kinematic} emerges as a particular case of the GFE. 
For steady planar flows we show a stronger planar flow equivalence (PFE) which fixes the entire stress tensor and maps steady states of different planar flows onto each other. 
We verify both results with numerical simulations for models in the PS class and show that they fail for models such as White-Metzner outside of it.
Furthermore, through molecular dynamics simulations of finitely-extensible dumbbells, we show that closed models such as FENE-P display the equivalence only by virtue of their closure approximation \cite{hillebrand2026comment}.

\textit{Principal-Stretch Class Constitutive Equations} ---
Let $\bm{X}$ be a conformation or stress tensor. We propose to generalise the aforementioned constitutive equations within a  `principal-stretch class' of the form
\begin{equation}
    \alpha(\bm{X})\overset{\square}{\bm{X}}+a(\bm{X})+\beta(\bm{X},\mathbf{D})b(\bm{X})=2\eta(\bm{X})\mathbf{D},
    \label{1}
\end{equation}
which we refer to as the PS class in the remainder of this Letter.
Here, $\overset{\square}{\bm{X}}$ is the Gordon-Schowalter derivative
\begin{equation*}
  \overset{\square}{\bm X}
  =\frac{\mathrm D\bm X}{\mathrm Dt}-\bm L\cdot\bm X-\bm X\cdot\bm L^{\mathsf T}
   +\xi\,(\bm D\cdot\bm X+\bm X\cdot\bm D),
\end{equation*}
with $0\le \xi \le2$ the slip parameter, and where $a(\bm{X})$ and $b(\bm{X})$ are isotropic tensor functions, $\alpha(\bm{X})$ and $\eta(\bm{X})$ are functions of the invariants of $\bm{X}$ (or possibly constant), and $\beta(\bm X,\bm D)$ depends on $\bm X$ only through its invariants and on $\bm D$ only
through the scalars $\mathrm{tr}(\bm X^k\cdot\bm D)$, $k=1,2$ (by the Cayley-Hamilton theorem, $k=1,2$ is general); for example, the convective
constraint release term of the Rolie-Poly model contains
$\bm\kappa:\bm A=\mathrm{tr}(\bm D\cdot\bm A)$, with $\bm\kappa=(\nabla\bm v)^{\mathsf T}$, since $\bm A$ is symmetric. 
Constitutive equations in the PS class have microstructure defined by a single tensor $\bm X$, pictured as an ellipsoid with axes $\bm e_i$ (the eigenvectors of $\bm X$) and squared semi-axes given by its eigenvalues $\bm x_i$. In the principal frame, a flow consists of stretching along the axes at rates $\dot\epsilon_i$ (defined below), shearing between them according to the off-diagonal components of $\bm{D}$, and rotation from the components of the vorticity tensor $\bm{W}=\frac{1}{2}(\bm{L}-\bm{L}^T)$. In the principal stretch-class only stretching changes the axis lengths while the other two actions merely turn the ellipsoid, which underlies the equivalences below. In the
White--Metzner model the relaxation time depends on $\bm D:\bm D$, which includes the shearing between the axes, so a flow that only tilts the ellipsoid still changes how fast it relaxes. In a multimode model several ellipsoids point in different directions, so a flow that only rotates one of them stretches another, and there is no single frame in which the flow acts as pure stretching. For FENE dumbbells the microstructure is a distribution of connectors, and the spring force is
dominated by its most stretched members. Two distributions with the same ellipsoid
$\langle\bm r\bm r\rangle$ (with $\bm r$ the connector tensor) can therefore carry different stresses, and tumbling in rotational flows broadens the distribution in a way stretching alone does not. A Newtonian solvent adds a stress aligned with $\bm D$ rather than with $\bm X$, so it must be subtracted before the GFE is applied.

\vspace{0.2 em}

\textit{General Flow Equivalence (GFE)---}
Our first main result is the following general flow equivalence (GFE): suppose $\bm X(t)$ falls in the principal-stretch class along a material pathline with velocity gradient $\bm L(t)$, starting from rest ($\bm X(0)$ isotropic), and that its eigenvalues remain distinct for $t>0$, so that the unit eigenvectors $ \bm{e}_i'(t)$ can be chosen to vary smoothly in time. Then if we define
\begin{equation}
    \overset{\cdot}{\epsilon}_i\equiv \bm{e}_i'(t)\cdot\mathbf{D}(t)\cdot \bm{e}_i'(t)
    \label{2},
\end{equation}
the eigenvalues $x_i$ of $\bm{X}$ satisfy
\begin{equation}
    \alpha(\overset{\cdot}{x}_i-2(1-\xi)\overset{\cdot}{\epsilon}_ix_i)+a_i(x_1,x_2,x_3)+\beta b_i(x_1,x_2,x_3) = 2\eta \overset{\cdot}{\epsilon_i}
    \label{3}.
\end{equation}
These are exactly the constitutive equations under shear-free flow with velocity gradient $\bm{L} =\mathrm{diag}(\overset{\cdot}{\epsilon}_1,\overset{\cdot}{\epsilon}_2,\overset{\cdot}{\epsilon}_3)$, written in a fixed frame aligned with the axes. Thus the $x_i$ coincide at all times with the principal values of the shear-free flow diag($\dot\epsilon_i(t)$) started from rest. 
The eigenframe rotates according to
\begin{equation}
    \Omega_{ij}=W'_{ij}+D'_{ij}\frac{(1-\xi)(x_i+x_j)+2\eta/\alpha}{x_j-x_i},\quad i\neq j
\end{equation}
In the special case of simple steady shear flow where the $L_{12}$ is $\overset{\cdot}{\gamma}$ and all other components zero, the steady state of Eq.~\eqref{3} reproduces exactly the result of Ref.~\cite{king2026kinematic} for planar extensional viscosity as a function of the effective extension rate. 

For mixed planar flows of the form
\begin{equation}
    \bm{L}=\overset{\cdot}{\gamma}_\mu\begin{bmatrix} 0 & 1 & 0 \\ \mu & 0 & 0 \\ 0 & 0 & 0 \end{bmatrix},
    \label{5}
\end{equation}
(where the flow-type parameter $\mu=-1,0,1$ give rotation, shear, and extensional flow respectively) the stress tensor has eigenvalues
\begin{equation*}
    x_{1,2}=\frac{1}{2}(\sigma_{11}+\sigma_{22})\pm\frac{1}{2}\sqrt{N_1^2+4\sigma_{12}^2}
\end{equation*}
At any instant, let $\chi$ be the angle between the most tensile principal axis of the
stress, $\bm e_1'=(\cos\chi,\sin\chi,0)$, and the flow direction $\bm e_1$. Diagonalising the
in-plane block of $\bm\sigma$ gives
\begin{align*}
  \cos2\chi=\frac{N_1}{\Delta\sigma},\quad 
 \sin2\chi=\frac{2\sigma_{12}}{\Delta\sigma}, \\
  \qquad \Delta\sigma=\sigma_1-\sigma_2=\sqrt{N_1^2+4\sigma_{12}^2}.
\end{align*}
Since $\bm D=\tfrac12(1+\mu)\dot\gamma_\mu(\bm e_1\bm e_2+\bm e_2\bm e_1)$, the rates of
stretching along the principal axes of stress are
\begin{align*}
  \bm e_1'\!\cdot\bm D\cdot\bm e_1'&=-\,\bm e_2'\!\cdot\bm D\cdot\bm e_2'
  =\tfrac12(1+\mu)\dot\gamma_\mu\sin2\chi
  \\
  &=\frac{(1+\mu)\dot\gamma_\mu\,\sigma_{12}}{\Delta\sigma}\equiv\dot\epsilon_{\rm eff}\\
  \qquad \bm e_3'\!\cdot\bm D\cdot\bm e_3'&=0 
\end{align*}
This is purely kinematic: it holds at every instant, in steady or unsteady flow, and for
any material. Because the projected rates are $(\dot\epsilon_{\rm eff},-\dot\epsilon_{\rm eff},0)$,
in the stress eigenframe the flow stretches the material exactly as planar extension
does at rate $\dot\epsilon_{\rm eff}$.

For a steady flow of a material in the PS class, the GFE shows that this kinematic match is
also a match in stress: the principal stress difference equals that of steady planar
extension at $\dot\epsilon_{\rm eff}$, $\Delta\sigma=\eta_{P1}(\dot\epsilon_{\rm eff})\,\dot\epsilon_{\rm eff}$.
Hence
\begin{equation*}
  \eta_{P1}(\dot\epsilon_{\rm eff})=\frac{\Delta\sigma}{\dot\epsilon_{\rm eff}}
  =\frac{N_1^2+4\sigma_{12}^2}{(1+\mu)\dot\gamma_\mu\,\sigma_{12}},
\end{equation*}
which for $\mu=0$ reduces to the King--McKinley relation
$\eta_{P1}=4\eta[1+(N_1/2\sigma_{12})^2]$. In unsteady flow the second step does not hold
in this form: by the GFE, the principal stresses instead equal those of the shear-free flow
driven by the history $\dot\epsilon_{\rm eff}(t)$ from rest, not the steady $\eta_{P1}$.

For time-dependent flows, start-up shear maps onto planar extension with a time-dependent rate $\overset{\cdot}{\epsilon}_\mathrm{eff}$ which is decreasing for models without stress overshoot. Oscillatory shear maps onto oscillatory planar extension whose rate $\dot\epsilon_\mathrm{eff}(t)$ has period $\pi/\omega$. In general, complex time-dependent flow maps onto shear-free flow with a complex changing rate $\overset{\cdot}{\epsilon}_\mathrm{eff}$. In Fig. 1 we evidence the result by verifying it for mixed planar flows of the form \eqref{5}, for six values of $\mu$ and nine values of $\overset{\cdot}{\gamma}\tau$. The maximum relative deviation of viscosity between the mixed flow and shear-free numerical simulations is 4$\times 10^{-13}$ for PTT and $3\times 10^{-15}$ for the Giesekus model. 
\begin{figure}
    \centering
    \includegraphics[width=1.0\linewidth]{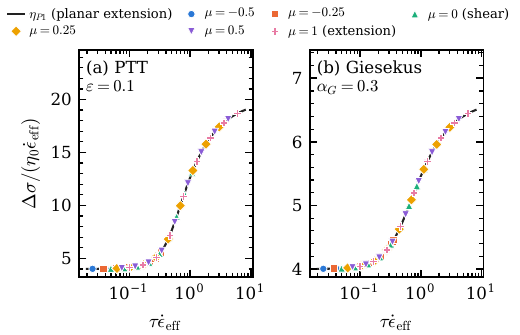}
    \caption{Steady mixed planar flows collapse onto planar extension. Symbols: principal
stress difference divided by the projected rate, $\Delta\sigma/(\eta_0\dot\epsilon_{\rm eff})$,
for steady flows of the form Eq.~\eqref{5} with flow-type parameter $\mu=-0.5,-0.25,0,0.25,0.5,1$ and nine strain rates
$0.1\le\dot\gamma_\mu\tau\le6$, plotted against the Weissenberg number $\tau\dot\epsilon_{1}$ where $\dot\epsilon_{1}$ is defined according to Eq.~\eqref{2}. Solid line: steady planar extensional
viscosity $\eta_{P1}(\dot\epsilon)$ from independent numerical simulations of planar extension
$\bm L=\mathrm{diag}(\dot\epsilon_1,-\dot\epsilon_1,0)$. (a) Linear PTT, $\varepsilon=0.1$;
(b) Giesekus, $\alpha_G=0.3$; $\eta_0=\tau=G=1$. Rotation-dominated ($\mu<0$), shear ($\mu=0$)
and extension-dominated ($\mu>0$) flows all collapse onto the same curve.}
\end{figure}
In Fig. 2 we stress-test the GFE with a velocity gradient
$\bm L(t)=\sum_{k=1}^{4}\bm A_k\sin(\omega_k t+\bm\phi_k)$, made traceless, whose nine components have Gaussian amplitudes (standard deviation $0.6/\tau$) and uniform random phases on the interval [$0,2\pi$]. The four frequencies, $\omega_k\tau=0.25$, $0.29$, $0.57$ and $0.99$, are incommensurate, so the flow never repeats, and they range from quasi-steady ($\omega\tau\ll1$) to comparable with the relaxation rate
($\omega\tau\approx1$), where elastic memory matters. The flow is strongly nonlinear: the largest stretching rate has a time average of $1.5/\tau$ (maximum $2.4/\tau$) and exceeds the coil--stretch rate $1/2\tau$ for 98\% of the run, and the vorticity is comparable, $\tau|\bm W|\approx1.2$ on average. All modes therefore contribute, including rotation, and the principal axes turn in
three dimensions. Each model starts from thermal equilibrium in quiescent conditions before the flow is turned on at $t=0$. At every instant the stress is diagonalised to obtain $\dot\epsilon_i(t)$, which drives an independent simulation of the shear-free flow, and the two sets of principal stresses are then compared. The principal stresses from this random flow match closely those of shear-free flow with the projected extension rates for the PTT model, while the White-Metzner model shows significant discrepancies, evidencing the criterion of constitutive models belonging to the PS class. 
\begin{figure}
    \centering
    \includegraphics[width=1.0\linewidth]{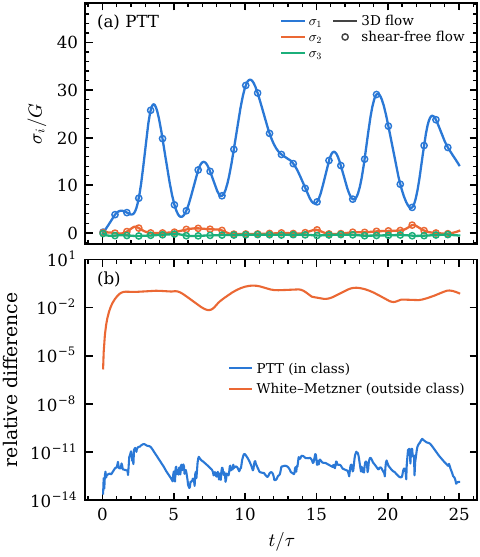}
    \caption{ General Flow Equivalence (GFE) tested on arbitrary time-dependent three-dimensional flow for a model in class (1) and a model not in class (White-Metzner). The imposed velocity gradient $\bm L(t)$ is smooth, random, traceless and aperiodic, with all nine components active. Units: $\eta_0=\tau=G=1$, where $\tau$ is the relaxation time of the model. (a) Principal stresses $\sigma_1>\sigma_2>\sigma_3$ of the linear PTT model, with $\varepsilon=0.1$, which lies in the  PS class. Curves: three-dimensional flow. Open circles: independent numerical simulation of the equivalent shear-free flow. (b) Relative difference between the two, $\max_i|\sigma_i^{\rm 3D}-\sigma_i^{\rm sf}|/\max_{t,i}|\sigma_i^{\rm 3D}|$, for PTT ($\le 7\times10^{-11}$, the integration accuracy) and for the White--Metzner model,  which lies outside the class because its relaxation time depends on $|\bm D|$.}
    \label{fig:placeholder}
\end{figure}

\vspace{0.2 em}
\textit{Planar Flow Equivalence (PFE)} --- The previous result demonstrated an equivalence between the eigenvalues of the stress tensor $\bm{X}$ in response to a deformation $\mathbf{D}$ and those of a shear-free flow driven by the rates $\overset{\cdot}{\epsilon}_i=\bm{e}'_i\cdot\mathbf{D}\cdot \bm{e}'_i$. The following result shows, for the smaller family of mixed planar flows defined by Eq.~\eqref{5}, with $\mu\in(-1,1)$, that in steady state the equivalence can be strengthened from the eigenvalues to the full stress tensor. Every steady state of this family is simply a rotated copy of the steady state of planar extension, evaluated at a single effective extension rate. Whereas the previous result leaves the orientation of the principal axes to be determined by an evolution equation that is coupled to the rest of the problem, here the orientation is fixed by an algebraic balance. On one side, the vorticity rotates the principal axes towards the flow direction. On the other, the stretching component of the flow turns them back towards the stretching axis. The effective extension rate and the orientation are therefore both determined by the imposed flow and the material's planar extensional response. The result below solves that reduced problem exactly for steady planar flows. This makes it constructive, and it allows steady states of different members of the family, such as a mixed flow and simple shear, to be mapped onto one another.

To demonstrate the PFE within the PS class, we again consider mixed planar flows of the form Eq.~\eqref{5} with flow-type parameter \(\mu \in (-1,\,1)\). For the PFE, we introduce the additional three assumptions:
\begin{enumerate}
\item[(i)] for each $\dot\gamma_\mu$, starting from rest, the stress reaches a steady state $\bm X_s$;
\item[(ii)] at each projected rate $\dot\epsilon$, the steady eigenvalue equations
      [Eq.~(S15), with $(\dot\epsilon_1,\dot\epsilon_2,\dot\epsilon_3)=(\dot\epsilon,-\dot\epsilon,0)$]
      have a unique solution $\bm x^*(\dot\epsilon)$ on the branch reached from rest,
      and the steady state of simple shear at each rate is unique;
\item[(iii)] the in-plane principal values are distinct, labelled so that $x_1>x_2$,
      and $\sigma_{12}>0$, so that $0<\chi_s<\pi/2$ and $\dot\epsilon>0$.
\end{enumerate}
Here $\chi_s$ is the angle from the flow direction $\bm{e}_1$ to the most tensile in-plane principal axis $\bm{e}_1'$, and we let  $\bm{R}(\chi)$ denote the rotation about $\bm{e}_3$. Let $\bm{X}_s$ be the steady-state stress tensor associated with the flow of Eq.~$\eqref{5}$, let $X^*(\overset{\cdot}{\epsilon})$=diag($x_1^*,x_2^*,x_3^*$) be the matrix for steady state stress in the planar extension flow $\bm{L}=$diag$(\overset{\cdot}{\epsilon},-\overset{\cdot}{\epsilon},0)$, and define
\begin{align}
    \Delta\sigma^*(\overset{\cdot}{\epsilon})\equiv x_1^*-x_2^* \\
    K^*(\epsilon)\equiv(1-\xi)(x_1^*+x_2^*)+\frac{2\eta(\bm{x}^*)}{\alpha(\bm{x}^*)}
\end{align}
Then the following Planar Flow Equivalence (PFE) holds: the steady-state stress of the mixed flow \eqref{5} is related to $\bm{X}^*(\overset{\cdot}{\epsilon})$ by 
\begin{equation}
    \bm{X}_s=\bm{R}(\chi_s)\bm{X}^*(\overset{\cdot}{\epsilon})\bm{R}(\chi_s)^T
    \label{8}
\end{equation}
where $\overset{\cdot}{\epsilon}$ and $\chi_s$ satisfy
\begin{align}
    \sin 2\chi_s=2\overset{\cdot}{\epsilon}/ ((1+\mu)\overset{\cdot}{\gamma}_\mu) \label{9} \\
    \cos2\chi_s=\frac{1-\mu}{1+\mu}\frac{\Delta\sigma^*(\overset{\cdot}{\epsilon})}{K^*(\overset{\cdot}{\epsilon})}
    \label{10}
\end{align}
Conversely, any pair $(\overset{\cdot}{\epsilon},\chi_s)$ that satisfies Eqs.~\eqref{9} and \eqref{10} makes Eq.~\eqref{8} a steady state solution of Eq.~\eqref{5}.

Two steady flows of the family with parameters $\mu$ and $\mu'$ and the same projected rate $\dot\epsilon$ share $\bm X^*(\dot\epsilon)$, so by Eq.~\eqref{8} one is a rotation of the other,
$\bm X_{\mu'}=\bm R(\chi_{\mu'}-\chi_\mu)\,\bm X_\mu\,\bm R(\chi_{\mu'}-\chi_\mu)^T$.
Dividing their orientation laws Eq.~\eqref{10}, the material factor $\Delta\sigma^*/K^*$ cancels:
\begin{equation}
\frac{\cos2\chi_{\mu'}}{\cos2\chi_\mu}=\frac{(1-\mu')(1+\mu)}{(1+\mu')(1-\mu)} .
\end{equation}
Taking $\mu'=0$ gives a conversion of steady mixed-flow data into simple-shear data that involves no model parameters. From measured $(\sigma_{12}^\mu,N_1^\mu)$ at rate
$\dot\gamma_\mu$,
\small 
\begin{gather}
\Delta\sigma=\sqrt{(N_1^\mu)^2+4(\sigma_{12}^\mu)^2},\qquad
\dot\epsilon=\frac{(1+\mu)\dot\gamma_\mu\sigma_{12}^\mu}{\Delta\sigma},
\label{eq:gather1}\\
N_1^{s}=\frac{1+\mu}{1-\mu}N_1^\mu,\qquad
\sigma_{12}^{s}=\tfrac12\sqrt{\Delta\sigma^2-(N_1^{s})^2},\qquad
\dot\gamma_{s}=\frac{\dot\epsilon\,\Delta\sigma}{\sigma_{12}^{s}},
\label{eq:gather2}
\end{gather}
\normalsize
and $\eta(\dot\gamma_s)=\sigma_{12}^s/\dot\gamma_s$. A matching shear state exists
only if $N_1^s<\Delta\sigma$. Extension-dominated flows ($\mu>0$) can reach projected
rates that shear never reaches; for UCM, for example, shear gives
$\tau\dot\epsilon<1/2$. By contrast, predicting shear from \emph{pure} extension
requires $K^*$, and hence the model, because the orientation of pure extension is
fixed at $45^\circ$ regardless of the material.

\begin{figure}[ht!]
    \centering
    \includegraphics[width=1.0\linewidth]{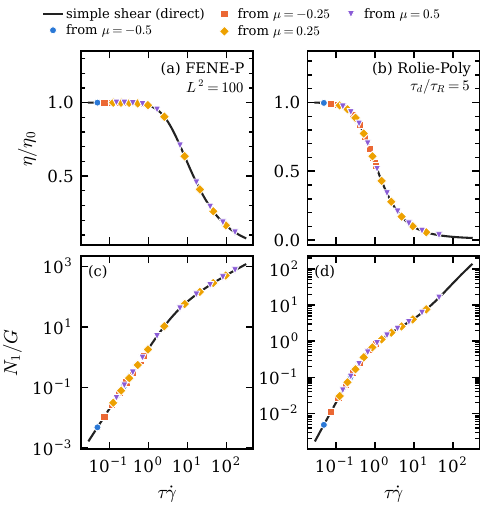}
    \caption{Steady shear material functions reconstructed from steady mixed-flow data using Eqs.~(12)--(13), with no model parameters. Top: shear viscosity $\eta/\eta_0$; bottom: first normal stress difference $N_1/G$, against $\tau\dot\gamma$. Curves: steady simple shear computed directly. Symbols: steady mixed flows of the form Eq.~\eqref{5} with flow-type parameter $\mu=-0.5,-0.25, 0.25,0.5$ and ten rates $0.1\le\dot\gamma_\mu\tau\le6$, mapped onto simple shear at the matching rate $\dot\gamma_s$. (a) FENE-P, $L^2=100$; (b) Rolie-Poly, $\tau_d/\tau_R=5$, $\beta=0.5$, $\delta=-0.5$, $\lambda^{\mathrm{RP}}_{\max}=5$; $\eta_0=\tau=G=1$ ($\tau=\tau_d$ for Rolie-Poly). Rotation-dominated flows map onto low shear rates and extension-dominated flows onto high ones. All 40 mixed flows per model have a matching shear state; predicted and  simulated values agree to $2.3\times10^{-14}$ (FENE-P) and $3.5\times10^{-14}$ (Rolie-Poly).}
    \label{fig:placeholder}
\end{figure}

In Fig. 3 we test this mapping. Steady mixed flows with $\mu=\pm0.25,\pm0.5$ and ten
rates $0.1\le\dot\gamma_\mu\tau\le6$ are mapped onto simple shear with Eqs.~(\ref{eq:gather1}),(\ref{eq:gather2}),
and the predicted $\eta(\dot\gamma_s)$ and $N_1^s$ are compared with independent steady shear numerical simulations at $\dot\gamma_s$. All 40 mixed flows per model have a
matching shear state, and the maximum relative difference is $2.3\times10^{-14}$ for
FENE-P and $3.5\times10^{-14}$ for Rolie-Poly, thus confirming the equivalence. 

\vspace{0.2 em}
\textit{Molecular Dynamics}--- 
Prompted by Hillebrand's observation that the FENE model does not show King\&McKinley's rheological equivalence, we here test the GFE and PFE beyond closed  constitutive equations. 
Thus, we consider the 
overdamped Langevin dynamics of molecular dumbbells in prescribed homogeneous flow \cite{Macosko1994},
\[
  \bm r'=\bm L\cdot\bm r-{2}{\zeta}^{-1}\bm F(\bm r)+\sqrt{{4k_BT}/{\zeta}}\,\bm\theta(t),
\]
where \(\langle\bm\theta\rangle=\bm 0\) and \(\langle\bm\theta(t)\bm\theta(t')\rangle=\bm I\,\delta(t-t')\) describe the thermal fluctuations, and \(\bm{F}(\bm r)=H\,k_s(\lambda;\lambda_{\max})\bm{r}\) is the spring force  with spring constant \(H\) 
and \(k_s\) the Pad\'e approximant detailed in the Appendix \cite{Dealy2018}.
Akin to the FENE model, for small dimensionless extensions \(\lambda=\sqrt{H/3k_\mathrm{B}T}|\bm r|\ll \lambda_\mathrm{max}\) the  force becomes Hookean, while the force diverges if the  maximum extensibility is approached, \(\lambda \rightarrow \lambda_\mathrm{max}\).
In the Hookean regime,  the
ensemble-averaged stress \(\boldsymbol{\sigma}=n\langle \bm{rF}\rangle-nk_\mathrm{B}T\bm I\) reduces to a simple function of the second moment \(\langle \mathbf{rr}\rangle \) \cite{Macosko1994}, allowing for a reduction to the UCM constitutive equation within the PS class.
However, as \(\lambda\) approaches  \(\lambda_{\max}\), this closure breaks down, and with that the rheological equivalence inherent to the PS class.

Whether or not closure is violated depends on both the finite extensibility and on the applied flow, and is investigated through simulations  of dumbbells  that are near-Hookean (\(\lambda_\mathrm{max}=75\)) and strongly anharmonic (\(\lambda_\mathrm{max}=6\)),  see Appendix for details~\cite{Schaefer2022}.
The GFE was
tested in steady, fully three-dimensional flows, against independent simulations of the shear-free flow $\mathrm{diag}(\dot\epsilon_1,\dot\epsilon_2,\dot\epsilon_3)$. Rotated extensional flows, which have no
vorticity and must agree for any isotropic material, served as controls. The PFE was tested in the family \eqref{5}, against direct simulations of planar extension at $\dot\epsilon_{\rm eff}$.
Fig.~4a,b shows that both  equivalences hold to within \(0.8\%\) and \(5\%\) for the near-harmonic dumbbells, and within \(3\%\) for $\lambda\dot\epsilon\lesssim0.3$ for the anharmonic ones. However, Fig.~4c,d shows this fails for the anharmonic ones   beyond the coil--stretch rate $\tau\dot\epsilon=\tfrac12$: three-dimensional flows give up to 48\%
less principal stress difference than their shear-free counterparts, and steady shear gives up to \(55\%\) less than planar extension at the same $\dot\epsilon_{\rm eff}$, so the equivalence of Ref.~\cite{king2026kinematic} under-predicts $\eta_{P1}$, as found in Ref.~\cite{hillebrand2026comment}. The sign of the failure and its disappearance at full stretch are consistent with vorticity making dumbbells tumble, which broadens the connector distribution and, through finite extensibility, lowers the stress. The failure is also visible in mixed-flow data alone: $K\equiv\frac{1-\mu}{1+\mu} \Delta\sigma/\cos2\chi$, which by Eq.~\eqref{10} must equal $K^*(\dot\epsilon_{\rm eff})$ for every $\mu$, collapses for $\lambda_{\max}=75$ but not for $\lambda_{\max}=6$ (not shown). Comparing steady mixed flows at several $\mu$ thus tests class membership before the equivalence is used.
\begin{figure}
    \centering
    \includegraphics[width=1\linewidth]{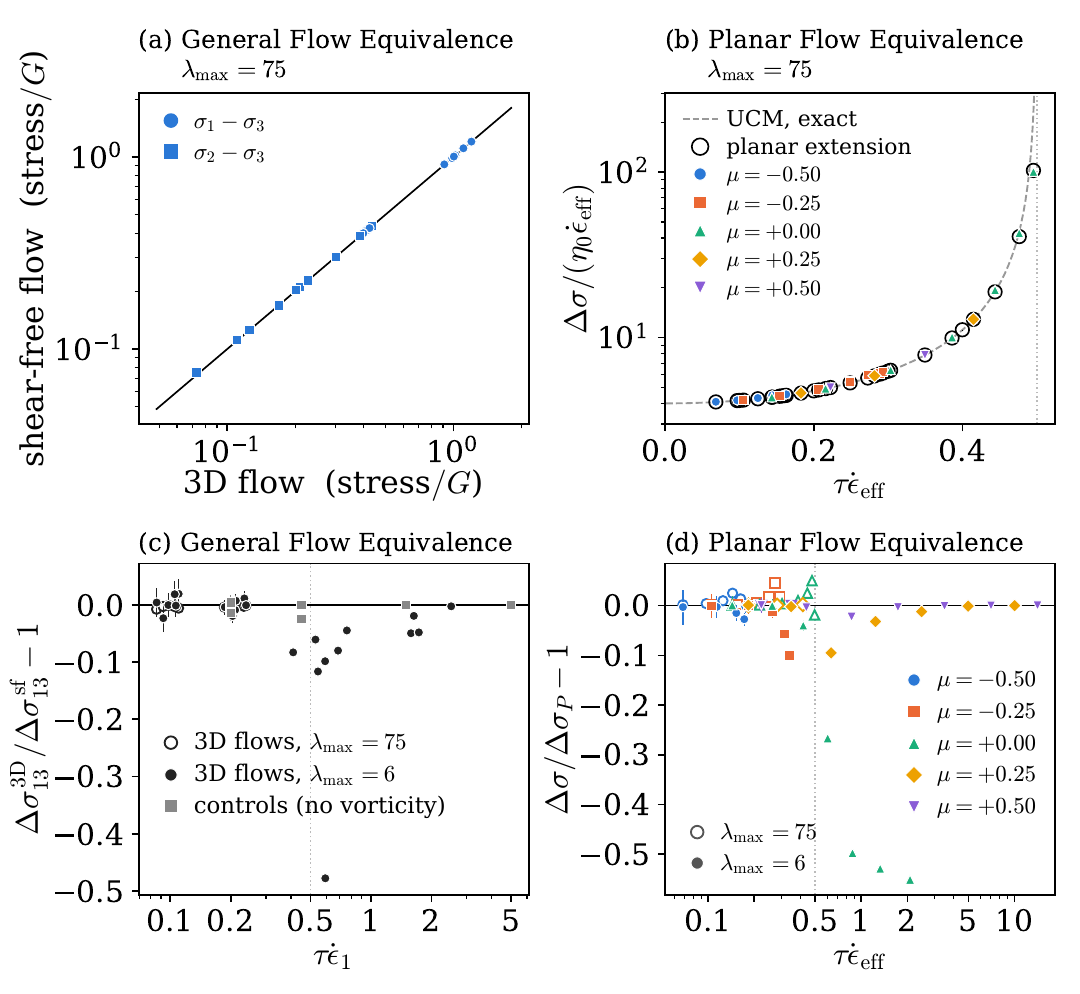}
    \caption{General and planar flow equivalence in molecular dynamics simulation of non-interacting dumbbells
with near-Hookean ($\lambda_{\max}=75$) and strongly anharmonic ($\lambda_{\max}=6$) springs.
Dotted lines: coil--stretch rate $\tau\dot\epsilon=\tfrac12$, with $\tau$ the measured dumbbell relaxation time (Appendix). (a) $\lambda_{\max}=75$: principal stress
differences in random three-dimensional flows against the equivalent shear-free flows.
(b) $\lambda_{\max}=75$: steady planar flows \eqref{5} at their projected rate (filled symbols) against
direct planar extension (open circles) and the exact UCM result $4/(1-4\tau^2\dot\epsilon^2)$
(dashed). (c, d) Relative deviations for both springs (open: $\lambda_{\max}=75$; filled:
$\lambda_{\max}=6$): (c) general flow equivalence (GFE), with controls without vorticity (squares);
(d) planar flow equivalence (PFE), coloured by flow-type parameter $\mu$. Simulation details and
error details in the Appendix. }
    \label{fig:MD}
\end{figure}

\vspace{0.2 em}
\textit{Conclusions} --- We have shown the existence of a general flow equivalence (GFE) between the principal stresses in arbitrary time-dependent homogenous flow and shear-free flow, as well as the existence of a stronger planar flow equivalence (PFE) between entire stress tensors for steady planar flows. The GFE greatly generalizes the equivalence result of King and McKinley \cite{king2026kinematic}, and moreover clarifies the conditions under which it was applicable, which had been brought into question by Hillebrand~\cite{hillebrand2026comment}. We have demonstrated the usage of the GFE and PFE in several numerical constitutive equations simulations as well as in coarse-grained molecular dynamics simulations. These results bear directly on instrument design. (i) For torsional rheometers, the GFE gives
an exact mapping for any homogeneous, time-dependent protocol, including exponential shear and
cyclic exponential waveforms \cite{kroo2025unifying}: the principal stress difference equals that of planar
extension driven by $\dot\epsilon_{\rm eff}(t)=\tfrac12\dot\gamma(t)\sin2\chi(t)$, which requires only
the measured shear stress and $N_1$. (ii) In cross-slots, four-roll mills and other
mixed-flow devices \cite{drabek2023measurement, haward2023extensional} flow birefringence measures $\Delta\sigma$ and $\chi$ directly, so
Eqs.~(9)--(10) turn regions of mixed kinematics ($0<\mu<1$), usually discarded, into planar
extensional data. The results thus serve a practical purpose to experimentalists in allowing new means of accessing extensional flow data which is often experimentally difficult, and also are of theoretical interest for the study of complex fluid behaviour by establishing powerful and unexpected equivalence results between different flow-types, as well as clarifying recent results of interest.

\vspace{0.2em}
\textit{Data Availability ---}~All data and reproduction scripts are publicly available on Zenodo [doi to be generated]. The Molecular Dynamics code that generated the data in Fig.~\ref{fig:MD} is available on request.

\vspace{0.2em}
\textit{Acknowledgements ---}~JP and CS were supported by EPSRC DLA [Grant no. EPSRC EP/Z534997/1].
\newpage
\bibliography{sorsamp}%

@article{king2026kinematic,
  title={Kinematic and rheological equivalence of steady shearing and planar extensional flows},
  author={King, Nicholas and McKinley, Gareth H},
  journal={Physical Review Letters},
  volume={137},
  number={14},
  pages={144003},
  year={2026},
  publisher={APS}
}

@article{sawyers1977possible,
  title={On the possible values of the strain invariants for isochoric deformations},
  author={Sawyers, Kenneth N},
  journal={Journal of Elasticity},
  volume={7},
  number={1},
  pages={99--102},
  year={1977},
  publisher={Springer}
}

@book{Dealy2018,
  author    = {Dealy, John M. and Read, Daniel J. and Larson, Ronald G.},
  title     = {Structure and Rheology of Molten Polymers:
               From Structure to Flow Behavior and Back Again},
  edition   = {2},
  year      = {2018},
  publisher = {Carl Hanser Verlag},
  address   = {Munich},
  isbn      = {978-1-56990-611-8}
}

@article{chong1990general,
  title={A general classification of three-dimensional flow fields},
  author={Chong, Min S and Perry, Anthony E and Cantwell, Brian J},
  journal={Physics of Fluids A: Fluid Dynamics},
  volume={2},
  number={5},
  pages={765--777},
  year={1990},
  publisher={American Institute of Physics}
}

@article{drabek2023measurement,
  title={Measurement and modeling of uniaxial and planar extensional viscosities for linear isotactic polypropylenes},
  author={Drabek, Jiri and Zatloukal, Martin},
  journal={Physics of Fluids},
  volume={35},
  number={1},
  year={2023},
  publisher={AIP Publishing}
}

@article{haward2023extensional,
  title={Extensional rheometry of mobile fluids. Part II: Comparison between the uniaxial, planar, and biaxial extensional rheology of dilute polymer solutions using numerically optimized stagnation point microfluidic devices},
  author={Haward, Simon J and Varchanis, Stylianos and McKinley, Gareth H and Alves, Manuel A and Shen, Amy Q},
  journal={Journal of Rheology},
  volume={67},
  number={5},
  pages={1011--1030},
  year={2023},
  publisher={AIP Publishing}
}

@article{kroo2025unifying,
  title={A unifying perspective on measuring transient planar extensional viscosity from exponential shear},
  author={Kroo, LA and Nicholson, RA and Boehm, MW and Baier, SK and McKinley, GH},
  journal={arXiv preprint arXiv:2506.16667},
  year={2025}
}

@article{connell2022influence,
  title={Influence of volume and aspect ratio of liquid bridges on capillary breakup rheometry},
  author={Connell, Joseph and Rudman, Murray and Prabhakar, Ranganathan},
  journal={Physics of Fluids},
  volume={34},
  number={3},
  year={2022},
  publisher={AIP Publishing}
}

@article{petrie2006extensional,
  title={Extensional viscosity: A critical discussion},
  author={Petrie, Christopher JS},
  journal={Journal of non-newtonian fluid mechanics},
  volume={137},
  number={1-3},
  pages={15--23},
  year={2006},
  publisher={Elsevier}
}

@article{petrie2006one,
  title={One hundred years of extensional flow},
  author={Petrie, Christopher JS},
  journal={Journal of non-newtonian fluid mechanics},
  volume={137},
  number={1-3},
  pages={1--14},
  year={2006},
  publisher={Elsevier}
}

@incollection{james1993critical,
  title={A critical appraisal of available methods for the measurement of extensional properties of mobile systems},
  author={James, DF and Walters, K},
  booktitle={Techniques in rheological measurement},
  pages={33--53},
  year={1993},
  publisher={Springer}
}

@article{keshavarz2015studying,
  title={Studying the effects of elongational properties on atomization of weakly viscoelastic solutions using Rayleigh Ohnesorge Jetting Extensional Rheometry (ROJER)},
  author={Keshavarz, Bavand and Sharma, Vivek and Houze, Eric C and Koerner, Michael R and Moore, John R and Cotts, Patricia M and Threlfall-Holmes, Philip and McKinley, Gareth H},
  journal={Journal of non-Newtonian fluid mechanics},
  volume={222},
  pages={171--189},
  year={2015},
  publisher={Elsevier}
}

@article{haward2012optimized,
  title={Optimized cross-slot flow geometry for microfluidic extensional rheometry},
  author={Haward, Simon J and Oliveira, M{\'o}nica SN and Alves, Manuel A and McKinley, Gareth H},
  journal={Physical Review Letters},
  volume={109},
  number={12},
  pages={128301},
  year={2012},
  publisher={APS}
}

@article{hachmann2003rheometer,
  title={Rheometer for equibiaxial and planar elongations of polymer melts},
  author={Hachmann, P and Meissner, J},
  journal={Journal of Rheology},
  volume={47},
  number={4},
  pages={989--1010},
  year={2003},
  publisher={The Society of Rheology}
}

@article{nguyen2015response,
  title={Response of an entangled polymer solution to uniaxial and planar deformation},
  author={Nguyen, DA and Bhattacharjee, PK and Sridhar, Tamarapu},
  journal={Journal of Rheology},
  volume={59},
  number={3},
  pages={821--833},
  year={2015},
  publisher={AIP Publishing}
}

@article{Schaefer2022,
  author  = {Schaefer, Charley and McLeish, Tom C. B.},
  title   = {Theoretical rheo-physics of silk: {I}ntermolecular associations reduce the critical
             specific work for flow-induced crystallization},
  journal = {Journal of Rheology},
  volume  = {66},
  pages   = {515--534},
  year    = {2022},
  doi     = {10.1122/8.0000411}
}

@article{hillebrand2026comment,
  title={Comment on" Kinematic and Rheological Equivalence of Steady Shearing and Planar Extensional Flows"},
  author={Hillebrand, Fabian},
  journal={arXiv preprint arXiv:2611.18048},
  year={2026}
}

@article{warner1972kinetic,
  title={Kinetic theory and rheology of dilute suspensions of finitely extendible dumbbells},
  author={Warner Jr, Harold R},
  journal={Industrial \& Engineering Chemistry Fundamentals},
  volume={11},
  number={3},
  pages={379--387},
  year={1972},
  publisher={ACS Publications}
}

@article{bernstein1963study,
  title={A study of stress relaxation with finite strain},
  author={Bernstein, Barry and Kearsley, EA and Zapas, LJ},
  journal={Transactions of the Society of Rheology},
  volume={7},
  number={1},
  pages={391--410},
  year={1963},
  publisher={The Society of Rheology}
}

@book{bird1987dynamics,
  title={Dynamics of polymeric liquids, volume 2: Kinetic theory},
  author={Bird, R Byron and Curtiss, Charles F and Armstrong, Robert C and Hassager, Ole},
  year={1987},
  publisher={John Wiley \& Sons}
}

@article{PhanThien1977,
  title     = {A new constitutive equation derived from network theory},
  author    = {Phan-Thien, Nhan and Tanner, Roger I.},
  journal   = {Journal of Non-Newtonian Fluid Mechanics},
  volume    = {2},
  number    = {4},
  pages     = {353--365},
  year      = {1977},
  publisher = {Elsevier},
  doi       = {10.1016/0377-0257(77)80021-9}
}

@article{likhtman2003simple,
  title={Simple constitutive equation for linear polymer melts derived from molecular theory: Rolie--Poly equation},
  author={Likhtman, Alexei E and Graham, Richard S},
  journal={Journal of Non-Newtonian Fluid Mechanics},
  volume={114},
  number={1},
  pages={1--12},
  year={2003},
  publisher={Elsevier}
}

@article{Giesekus1982,
  title     = {A simple constitutive equation for polymer fluids based on the concept of deformation-dependent tensorial mobility},
  author    = {Giesekus, Hanswalter},
  journal   = {Journal of Non-Newtonian Fluid Mechanics},
  volume    = {11},
  number    = {1--2},
  pages     = {69--109},
  year      = {1982},
  publisher = {Elsevier},
  doi       = {10.1016/0377-0257(82)85016-7}
}

@article{Johnson1977,
  title     = {A model for viscoelastic fluid behavior which allows non-affine deformation},
  author    = {Johnson, Jr., M. W. and Segalman, D.},
  journal   = {Journal of Non-Newtonian Fluid Mechanics},
  volume    = {2},
  number    = {3},
  pages     = {255--270},
  year      = {1977},
  publisher = {Elsevier},
  doi       = {10.1016/0377-0257(77)80003-7}
}

@book{Macosko1994,
  author    = {Christopher W. Macosko},
  title     = {Rheology: Principles, Measurements, and Applications},
  year      = {1994},
  publisher = {Wiley-VCH},
  address   = {New York},
  isbn      = {978-0-471-18575-8},
  series    = {Advances in Interfacial Engineering Series},
  note      = {Reprint edition, Wiley-VCH},
}

@article{white1963development,
  title     = {Development of constitutive equations for polymeric melts and solutions},
  author    = {White, James L. and Metzner, Arthur B.},
  journal   = {Journal of Applied Polymer Science},
  volume    = {7},
  number    = {5},
  pages     = {1867--1889},
  year      = {1963},
  publisher = {Wiley Online Library},
  doi       = {10.1002/app.1963.070070524}
}

\newpage

\setcounter{equation}{0}
\renewcommand{\theequation}{S\arabic{equation}}
\setcounter{page}{1}
\renewcommand{\thepage}{S\arabic{page}}
\setcounter{figure}{0}
\renewcommand{\thefigure}{S\arabic{figure}}

\section{Appendix}
\subsection{GFE Proof}
Let $\bm R(t)$ be the orthogonal matrix whose columns are the eigenvectors $\bm{e}_i'(t)$, so that $\bm X=\bm R\bm X'\bm R^T$ with $\bm X'=\mathrm{diag}(x_1,x_2,x_3)$, and define $\bm L'=\bm R^T\bm L\bm R$, $\bm D'=\bm R^T\bm D\bm R$, $\bm W'=\bm R^T\bm W\bm R$ and the spin of the eigenframe $\bm\Omega=\bm R^T\dot{\bm R}$, which is antisymmetric because
$\bm R^T\bm R=\bm I$. By applying the rotation $\bm{R}^T(\cdot)\bm{R}$ to every term of $(1)$ we get
\begin{align}
    (\bm R^T\overset{\cdot}{\bm X}\bm R)_{ij}=\overset{\cdot}{x}_i\delta_{ij}+\Omega_{ij}(x_j-x_i) \\
    \bm R^T(\bm L\bm X+\bm X\bm L^T)\bm R=\bm L'\bm X'+\bm X'\bm L'^T \\
    (\bm R^T(\bm D\cdot \bm X+\bm X\cdot \bm D)\bm R)_{ij}=D'_{ij}(x_j+x_i) \\
    \bm R^T\bm a(\bm X)\bm R=\bm a(\bm X'), \bm R^T\bm b(\bm X)\bm R=\bm b(\bm X') \\
    \alpha(\bm X) = \alpha(\bm X'),\beta(\bm X,\bm D)=\beta(\bm X',\bm D')
\end{align}
(S1) follows from differentiating $\bm R^T\bm R=\bm I$ and $\bm X=\bm R\bm X'\bm R^T$. For (S2) we note $\bm R^T(\bm L\bm X+\bm X\bm L^T)\bm R=\bm R^T\bm L(\bm R\bm R^T)\bm X\bm R+\bm R^T\bm X(\bm R\bm R^T)\bm L^T\bm R=\bm L'\bm X'+\bm X'\bm L'^T$. Then using that the diagonality of $\bm X'$ gives $X'_{kj}=x_j\delta_{kj}$ and the decompositions $L'_{ij}=D'_{ij}+W'_{ij},L'_{ji}=D'_{ij}-W'_{ij}$ (where $\bm{W}$ is the antisymmetric vorticity tensor) yields the result after substitution. (S3) follows from similarly using the identity $\bm R^T\bm R=\bm{I}$. (S4) follows from the functions being isotropic. (S5) follows from $\alpha,\beta$ being invariant to transformations by stipulation and $\mathrm{tr}(\bm X^k\bm D)=\mathrm{tr}(\bm R\bm X'^k\bm R^{\mathsf T}\bm D)
=\mathrm{tr}(\bm X'^k\bm R^{\mathsf T}\bm D\bm R)=\mathrm{tr}(\bm X'^k\bm D')
=\sum_i x_i^k\,\dot\epsilon_i ,$ using that the trace is cyclic. With this established, substitution of (S1)-(S5) yields $(3)$ by taking diagonal components. For $i\neq j$, the isotropic terms vanish and we have
\begin{equation*}
    \alpha[(\Omega_{ij}-W'_{ij})(x_j-x_i)-(1-\xi)D'_{ij}(x_i+x_j)]=2\eta D'_{ij} 
\end{equation*}
and dividing by $\alpha(x_j-x_i)\neq0$ gives (4).

\subsection{PFE Proof}
First we show that 
\begin{equation}
    \bm{X}_s=\bm{R}(\chi_s)\bm{X}^*(\overset{\cdot}{\epsilon})\bm{R}(\chi_s)^T
\end{equation}
holds by showing that $\bm{e}_3$ is an eigenvector of $\bm{X}$. Write $\bm{X}$ in the block form
\begin{align}
   \bm{X}= \begin{bmatrix} \bm{X}_p & \bm{c}  \\ \bm{c}^T & X_{33}  \end{bmatrix} \\
   \bm{X}_p\equiv \begin{bmatrix} X_{11} & X_{12}  \\ X_{12} & X_{22}  \end{bmatrix} \\
   \bm{c}=\begin{bmatrix} X_{13}  \\ X_{23}  \end{bmatrix}
\end{align}
We also write the other tensors in the constitutive equation (1) in block form:
\begin{align}
    \bm{L}_s=\begin{bmatrix} \Bell & \bm{0}  \\ \bm{0} & 0  \end{bmatrix} \\
    \mathbf{d}= \begin{bmatrix} \mathbf{D} & \bm{0}  \\ \bm{0} & 0  \end{bmatrix} \\
    \Bell \equiv\overset{\cdot}{\gamma}_\mu\begin{bmatrix} 0 & 1  \\ \mu & 0  \end{bmatrix} \\
    \mathbf{D}\equiv \frac{1}{2}(\Bell + \Bell^T)
\end{align}
Multiplying out the blocks, the upper right block in each term of (1) becomes (neglecting scalar functions as they preserve the block structure and writing $\bm{a}(\bm{X})=a_0\bm{I}+a_1\bm{X}+a_2\bm{X}^2$ and $\bm{b}(\bm{X})=b_0\bm{I}+b_1\bm{X}+b_2\bm{X}^2$:
\begin{itemize}
    \item $(\bm{LX}+\bm{XL}^T)\to\Bell\bm{c}$
    \item $\xi(\bm{DX}+\bm{XD})\to\xi\bm{dc}$
    \item $\bm{a}\to a_1\bm{c}+a_2(\bm{X}_p+X_{33}\bm{I})\bm{c}$ 
    \item $\bm{b}\to b_1\bm{c}+b_2(\bm{X}_p+X_{33}\bm{I})\bm{c}$ 
    \item $2\eta\mathbf{D}\to 0$
\end{itemize}
Since each of these terms is of the form of a matrix multiplying $\bm{c}$, $\bm{c}$ can be written as the solution of a homogeneous matrix ODE. As it is homogeneous and $\bm{c}(0)=\bm{0}$ starting from rest, $\bm{c}=\bm{0}$ is a unique solution, so (S7) has only the $\bm{X}_p$ and $X_{33}$ blocks possibly non-zero. By assumption the steady state $\bm X_s$ is the limit of this start-up trajectory as $t\to\infty$, so $\bm X_s$ is block-diagonal too. This block diagonality then implies $\bm{X}\bm{e}_3=X_{33}\bm{e}_3$, so $\bm{e}_3$ is a principal axis with eigenvalue $x_3=X_{33}$. The equivalence then follows from the spectral theorem (which implies the other two orthogonal eigenvectors lie in the $(\bm{e}_1,\bm{e}_2)$ flow plane) and the fact that $\bm{R}(\chi_s)$ is a matrix of eigenvectors of $\bm{X}_s$. With this established, we can also write $\bm{e}'_1=(\cos(\chi_s),\sin(\chi_s),0)$ and $\bm{e}'_2=(-\sin(\chi_s), \cos(\chi_s),0)$, whence we get
\begin{equation}
    D'_{11}=\bm{e}'_1\cdot\mathbf{D}\cdot \bm{e}'_1=2D_{12}\sin(\chi_s)\cos(\chi_s)=D_{12}\sin(2\chi_s)
\end{equation}
establishing \eqref{9}.

Next we rotate the constitutive equation (1) into the principal axes in an identical manner to the proof of the previous result. Doing this, and taking the steady state yields the on diagonal components
\begin{equation}
    a_i+\beta b_i=2(\eta+(1-\xi)\alpha x_i)\overset{\cdot}{\epsilon}_i
\end{equation}
The planar extensional flow defined by diag($\overset{\cdot}{\epsilon},-\overset{\cdot}{\epsilon}$,0) has principal values which in the steady state also satisfy this equation. By assumption there is a unique solution, so $x_i=x^*_i(\overset{\cdot}{\epsilon})$ and $\Delta \sigma = \Delta \sigma^*(\overset{\cdot}{\epsilon})$ and $K=K^*(\overset{\cdot}{\epsilon})$.

The off-diagonal components yield the non-zero equation
\begin{equation}
    \alpha[-W'_{12}(x_2-x_1)-(1-\xi)D'_{12}(x_1+x_2)]=2\eta D'_{12}
\end{equation}
We can re-arrange this equation and apply formulas for $K$ and $\Delta\sigma^*$ to get
\begin{equation}
    W'_{12}\Delta\sigma^*=D'_{12}K^*\end{equation}
Since $X$ differs from $X^*$ by a rotation about the $\bm{e}_3$ axis and this does not affect the vorticity, we have
\begin{equation}
    W'_{12}=W_{12}=\frac{(1-\mu)\overset{\cdot}{\gamma}_\mu}{2}
\end{equation}
and by computing the $D_{12}$ component rotated into the eigenframe we get
\begin{equation}
    D'_{12}=\bm{e}'_1\cdot \mathbf{D}\cdot \bm{e}'_2 = \frac{(1+\mu)\overset{\cdot}{\gamma}_\mu}{2}\cos2\chi_s
\end{equation}
Substituting (S18) and (S19) into (S17) then yields \eqref{10}.

Conversely, let $(\dot\epsilon,\chi_s)$ satisfy \eqref{9} and \eqref{10}, and form
$\bm R(\chi_s)\bm X^*(\dot\epsilon)\bm R(\chi_s)^T$. In its eigenframe:
\begin{itemize}
\item its diagonal components satisfy the steady eigenvalue equations (S15), because $\bm X^*(\dot\epsilon)$ does and, by \eqref{9}, its projected rate is $\dot\epsilon$;
\item its $12$ component satisfies (S16), because (S16) is equivalent to (S17), which, by (S18)--(S19), is equivalent to \eqref{10};
\item its $13$ and $23$ components vanish.
\end{itemize}
These components together make up the full tensor equation, so it is a steady
solution of flow \eqref{5}. By the uniqueness assumption it is the steady state reached from rest. This proves \eqref{8} together with the converse.

\subsection{Molecular Dynamics}

Each dumbbell consists of two beads with friction coefficient $\zeta$ joined by a connector
$\bm r$. In a homogeneous flow with velocity gradient $\bm L$ ($L_{ij}=\partial v_i/\partial x_j$),
\begin{align*}
  \frac{d\bm r}{dt}=\bm L\cdot\bm r-\frac{2}{\zeta}\bm F(\bm r)+\sqrt{\frac{4k_BT}{\zeta}}\,\bm\theta(t),
  \qquad \langle\bm\theta\rangle=\bm 0, \\\quad \langle\bm\theta(t)\bm\theta(t')\rangle=\bm I\,\delta(t-t'),
\end{align*}
where $\bm\theta$ is Gaussian white noise. The spring force is
\begin{align*}
  \bm F(\bm r)=H\,k_s(\lambda;\lambda_{\max})\,\bm r,\qquad \\
  k_s(\lambda;\lambda_{\max})=\frac{(3-\lambda^2/\lambda_{\max}^2)(1-1/\lambda_{\max}^2)}
                                  {(1-\lambda^2/\lambda_{\max}^2)(3-1/\lambda_{\max}^2)},
\end{align*}
with $H$ the Hookean spring constant, $\lambda=|\bm r|/R_{\rm eq}$ the stretch ratio relative
to the equilibrium end-to-end vector $R_{\rm eq}=(3k_BT/H)^{1/2}$, and $\lambda_{\max}$ the maximum stretch
ratio. The finite-extensibility factor $k_s$ is the normalised Cohen--Pad\'e approximation to
the inverse Langevin function used in Ref.~\cite{Schaefer2022}: $k_s(1)=1$, $k_s\to1$ for
$\lambda_{\max}\to\infty$ (Hookean springs), and $k_s$ diverges as $\lambda\to\lambda_{\max}$.
In the notation of the main text, $f(r^2)\equiv k_s$. The maximum length
$\lambda_{\max}r_{\rm eq}$ corresponds to a FENE parameter $b=HQ_0^2/k_BT=3\lambda_{\max}^2$,
i.e.\ $b\approx110$ for $\lambda_{\max}=6$ and $b\approx1.7\times10^4$ for $\lambda_{\max}=75$.
No associating groups were present, so $\zeta$ is constant. The polymer stress is
$\bm\sigma=n\langle\bm r\bm F(\bm r)\rangle-nk_BT\bm I$, with $n$ the number density of dumbbells.

Times are measured in the simulation unit $\tau_0$ of Ref.~\cite{Schaefer2022}. The relaxation time $\tau$
of each spring type is measured from its low-rate steady-shear response,
$\tau=\Psi_1/(2\eta_0)$, where $\eta=\sigma_{12}/\dot\gamma$ (zero-rate value $\eta_0$) and
$\Psi_1=N_1/\dot\gamma^2$; the modulus is $G=\eta_0/\tau$. For $\lambda_{\max}=75$, $\eta$ is
rate-independent, $N_2=0$, $\tau=0.41\,\tau_0$ and $G=1.00$ (in units of $nk_BT$), as for
the UCM model. For $\lambda_{\max}=6$, $\tau=0.39\,\tau_0$, with marked shear thinning. All
rates in Fig.~4 are made dimensionless with this $\tau$; for UCM, planar extension has no
steady state for $\tau\dot\epsilon\ge\tfrac12$.

The equations were integrated with the adaptive explicit scheme of Ref.~[24], with a
tolerance of $5\times10^{-3}$ on the relative change of $\lambda$ per step. In
rotation-dominated flows with $\lambda_{\max}=75$ and $\tau|\bm W|>1.3$, where
$|\bm W|\equiv(\bm W:\bm W)^{1/2}$, this tolerance spuriously stretched tumbling dumbbells
(by up to 22\% relative to exact UCM). These runs were repeated with tolerance
$5\times10^{-4}$, after which they agree with exact UCM to within 1\%. Each condition used
$10^4$ dumbbells and three independent seeds. Runs started from equilibrium, lasted at least
$40\tau$, and were averaged over their second half; error bars are block-bootstrap estimates
(10 blocks per run).

GFE tests used $\bm L=\dot\epsilon_0\bm A$, with $\bm A$ random, traceless, all nine
components non-zero and normalised so that its symmetric part has unit magnitude. Six such
$\bm A$ were used at $\tau\dot\epsilon_0=0.2$ and $0.45$ ($\lambda_{\max}=75$), extended to
$1.5$ and $5$ for $\lambda_{\max}=6$ with $\tau|\bm W|\le4$. The projected rates
$\dot\epsilon_i=\bm e_i'\cdot\bm D\cdot\bm e_i'$ from each steady stress defined an independent
shear-free run. Controls were uniaxial and planar extension along randomly rotated axes. PFE
tests used flow (5) with $-0.5\le\mu\le0.5$ and $\tau\dot\gamma_\mu=0.3$--$5$
($\lambda_{\max}=75$, with $\sqrt{\mu}\,\tau\dot\gamma_\mu\le0.45$ for $\mu>0$ to stay below the
coil--stretch rate) or $0.3$--$20$ ($\lambda_{\max}=6$). Each was compared with planar extension
at its $\dot\epsilon_{\rm eff}$. Runs that became numerically unstable at the highest stretch
($\lambda_{\max}=6$) were discarded.

\end{document}